\PassOptionsToPackage{super,sort&compress}{natbib}
\documentclass{article}
\usepackage{arxiv}
\usepackage[T1]{fontenc}
\usepackage[utf8]{inputenc}
\usepackage{mathptmx,courier}
\usepackage{microtype}
\usepackage{graphicx}
\usepackage{amsmath,amssymb,bm}
\usepackage{booktabs,array,tabularx}
\usepackage{siunitx}
\usepackage{caption}
\usepackage{natbib}
\usepackage{placeins}
\usepackage{xcolor}
\usepackage{hyperref}
\usepackage{soul}

\DeclareSIUnit{\molar}{\mole\per\litre}
\hypersetup{hidelinks,pdftitle={Embodied flow devices},
  pdfauthor={Paolo Guida, Elia Colleoni, Nico Residori, Giorgio Vilardi, William L. Roberts}}
\graphicspath{{figures/}}
\newcommand{\wbr}{\omega_{\mathrm{BR}}}
\newcommand{\e}{\mathrm{e}}
\newif\ifshowqueries\showqueriestrue

\newcolumntype{Y}{>{\raggedright\arraybackslash}X}
\DeclareCaptionLabelSeparator{pipe}{\ $|$\ }
\makeatletter
\renewcommand{\@maketitle}{%
  \begin{center}
    {\LARGE\bfseries \@title\par}
    \vspace{1em}
    {\normalsize \@author\par}
  \end{center}
  \vspace{0.8em}}
\makeatother
\title{Embodied flow devices}
\author{  Paolo Guida\textsuperscript{1}\thanks{Corresponding author: \href{mailto:paolo.guida@kaust.edu.sa}{\texttt{paolo.guida@kaust.edu.sa}}},
  Elia Colleoni\textsuperscript{1},
  Sylvain Michaux\textsuperscript{1},
  Nico Residori\textsuperscript{2},
  Giorgio Vilardi\textsuperscript{2}, and
  William L. Roberts\textsuperscript{1}\\[0.6em]
  \small\textsuperscript{1}Clean Energy Research Platform, King Abdullah University of Science and Technology\\
  \small 23655 Thuwal, Saudi Arabia\\[0.3em]
  \small\textsuperscript{2}
  \small Department of Chemical Engineering Materials Environment, Sapienza University of Rome\\
  \small Via Eudossiana 18, 00184 Rome, Italy}
\date{}
\begin{document}
\maketitle

\begin{abstract}
This work introduces the concept of embodied flow devices, systems that learn to interact with the flow as their environment, having perception and action built into the device itself. Processes carried out in flow devices are governed by transport structures that form and decay at scales beyond the reach of sensors, yet these devices are still operated through bulk variables and lumped models. Our architecture treats the fluid as the domain to be predicted and manipulated, and the actuators and sensors as a body interacting with it. The system consists of an action-conditioned neural operator that forecasts the internal flow at the same pace as the process itself effectively acting as a world model. The latter is coupled with a response model that maps commanded to delivered actions and with a planner that selects interventions based on objectives defined on the internal fields. As the device accumulates operational experience, the response model and the predictive models are updated, and each update is retained only if it reduces prediction error on held-out data. The concept is demonstrated by two configurations of a boundary-actuated flow cell. In the first, the device tracks a prescribed liquid level while maximising the model-predicted root-mean-square (r.m.s.) vorticity within a segregated region of the cell. In the second, iron salt solutions were fed into the system and reacted to form iron oxide particles, to preferentially direct the solid towards a selected outlet while maintaining a prescribed liquid level. The estimated share of collected product delivered to the designated receiver increased from 0.47 to 0.89 over experiments. The developed architecture offers a route for flow devices to act on their internal transport, from product routing and mixing to thermal hot spots.
\end{abstract}

\section*{Introduction}
The feasibility and optimality of most processes are determined by coupled transport phenomena spanning a wide range of characteristic spatial and temporal scales \cite{laporte2024multiphasic,neyt2021application,chew2026modeling}. This is true for a wide range of systems such as multiphase, where localised, non-equilibrium structures decide the outcome of transformations, as well as reactive systems, where mixing controls the rate at which change takes place, or for turbulent flows, in which fine structures affect efficiency \cite{qi2024breaking,jurtz2019advances,song2003microfluidic}. The same concept can be extended to the thermal management of electronics, such as circuit boards, and, more generally, to any process that can be modelled via systems of PDEs \cite{sarkar2026fast}. The features that determine the outcome of all these processes are often invisible to sensors and are exploited only at the design stage \cite{vinuesa2023experiments,hossain2025virtual}. In fact, while it is possible to leverage accurate simulations and \textit{ad hoc} experiments to inform the design of complex systems and make them more efficient, flexible and durable, it is rarely possible to steer their operation with the same degree of knowledge once the design is fixed \cite{kapteyn2021predictive,rasheed2020digital}. One limitation is the spatial resolution of sensors, or their temporal resolution, both of which undermine the capacity to capture data quickly enough for an intervention to be meaningful \cite{hossain2025virtual,vinuesa2023experiments,guida2026realtime}. In some instances, some parts of the domain might be just inaccessible. Other limiations concern the software side, with complex numerical simulations being orders of magnitude slower than the phenomena they are meant to represent \cite{chew2026modeling,mcquarrie2021data,kochkov2021machine}. Constrained by these limitations, the conventional control paradigm for flow devices centres on tracking macroscopic bulk variables (e.g., vessel-averaged temperatures, pressures, or fill levels), often modelled using lumped, zero-dimensional, empirical models \cite{bequette2023process,van2020zero}. Such lumped quantities, however, often fail to capture the localised internal structures that govern the conversion, selectivity, and stability of physical and chemical transformations. The inability to adapt to the pace of the process is particularly limiting when dealing with changes that arise outside the boundaries of the given unit operation.
Consider, for instance, recycling processes, mineral processing, or wastewater treatment \cite{reuter2019challenges,hodouin2011methods,olsson2012ica}. The feed changes constantly, so a design that is optimal for a given scenario might be suboptimal under different conditions. The standard measurement and control architecture steers the system with far less accuracy than was available during the design stage.
Numerical models have become substantially better at capturing the intricate dynamics of complex, multiscale fluid systems \cite{chew2026modeling,zhu2022review}. Architectures like the volume-of-fluid, Euler--Lagrange, and lattice-Boltzmann have been adopted to model phenomena such as bubble dynamics and fluid-solid interaction while the evolution of reactive flows has been tackled with detailed chemical kinetics or transported probability density functions (PDFs), most having limitations on their predictive accuracy that results from non-universal closures, grid resolution, and for which industrial-scale simulations require meshes of $10^9$--$10^{13}$ cells \cite{neau2024hpc,xu2024cfd}. Consequently, the utility of this predictive capability has been predominantly limited to the design phase, where computational wall times of hours or days are acceptable compared with the long timescales required to engineer and manufacture a system. For real-time optimisation and process control, the situation is markedly different. The relevant flow timescales are often short compared with the latency of high-fidelity solvers \cite{vinuesa2023experiments,guida2026realtime}. Most fluid-handling devices are therefore still operated by regulating bulk variables through static heuristics or through reduced-order models simple enough to be solved within the sampling interval of model predictive control (MPC) \cite{schwenzer2021review,bequette2023process,shin2020development,bangi2023deep,schulze2026nonlinear,wu2025tutorial}.  Spatially distributed models have been embedded in nonlinear MPC through PDAE-constrained dynamic optimisation \cite{jie2024nonlinear}. In most cases, however, the optimisation must be completed within one sampling interval, which limits the spatial resolution an internal model can achieve.
The exponential growth in computational resources over the past decade has enabled the adoption of data-driven algorithms that are revolutionising the applicability of high-order numerical simulations. It is in fact now possible to adopt surrogates trained on complex simulations or experimental data to enable refined control, thanks to their extremely short inference times \cite{Li2021FNO,guida2026data}. Artificial intelligence has also created new avenues for chemical discovery and synthesis, transferring principles from autonomous robotics to physical laboratories \cite{seifrid2022autonomous,abolhasani2023rise,tom2024self,canty2026past}. Building on the foundations of robot autonomy, namely perception, planning, and control \cite{gammelli2026principles}, mobile robotic chemists and programmable synthesis platforms now execute and optimise experimental campaigns with limited human intervention \cite{burger2020mobile,steiner2019organic,leonov2024integrated}. These architectures are particularly suitable to be applied to the field of flow chemistry \cite{mukhin2025role}, where fluidic self-driving laboratories are used to explore multi-step chemistries and catalytic reactor geometries autonomously \cite{volk2023alphaflow,tinajero2025reac}. However, even in these cutting-edge systems, the learning component centres on what happens outside the flow region. Robotic manipulators, in fact, move samples between discrete stations, and decision algorithms select the next experiment based on measurements acquired downstream \cite{burger2020mobile,volk2023alphaflow,tinajero2025reac}. Dynamic-flow platforms have recently taken inline, real-time characterisation development further, handling and/or imposing different reaction conditions continuously and monitoring the product stream at fast pace \cite{delgadolicona2025flow}. Even so, sensing and decision-making remain upstream and downstream of the unit operation. The continuous unit operations themselves are treated as black boxes, governed through their inlet conditions and evaluated at their outlets  \cite{tom2024self,mukhin2025role}. Consequently, the internal spatiotemporal flow that produces the transformation outcome remains beyond the reach of real-time observation and actuation.
Another consequence of artificial intelligence being combined with such large computational resources is the the development of increasingly sophisticated digital twins \cite{kapteyn2021predictive,chakraborty2021digital,birk2022digital}, architectures built to monitor complex systems by reconstructing their state. The concept of digital twins has found a valuable tool in neural-operator-based virtual sensors, which are used to infer distributed thermal-hydraulic fields in regions out of reach for probes, more than three orders of magnitude faster than finite-volume solvers \cite{hossain2025virtual,kobayashi2024digital}. Frameworks that close the loop between the twin and the decisions taken on the asset have been formalised \cite{kapteyn2021predictive,schena2024reinforcement,zhang2026regional,varetti2026adaptive,chen2026continual}. Yet, they typically act on low-dimensional states, such as categorical damage levels, closures of ordinary differential equations, or lumped parameters. Moreover, a twin is only as useful as its synchronisation with the physical system. When the asset drifts, models fixed offline become unrepresentative unless their parameters and transition dynamics are continuously updated with operational data \cite{chakraborty2021digital,birk2022digital,varetti2026adaptive}. Such drift is the norm in naturally unsteady applications such as the chemical recycling of plastics or the continuous processing of biogenic streams, where feedstock composition, viscosity, and surface tension change unpredictably, and it also arises within the device itself as it degrades with time or calibration degrades.
In this context, we introduce the concept of \emph{embodied flow devices}: continuous-processing systems that achieve internal physical agency by learning an evolving representation of their own fluid domain through an action-conditioned world model \cite{ha2018world,matsuo2022deep,hafner2025mastering}, while simultaneously learning how their actuators act upon that domain, in order to steer the internal dynamics towards prescribed objective functionals. The term is borrowed from embodied and physical intelligence, in which the capacity to act emerges from the coupling between a learned controller and the physical body through which it operates \cite{wang2026embodying,gepner2024fluidic,ray2026physical}. By separating the fast spatiotemporal forecasting of the fluid field, performed here by a neural operator \cite{Li2021FNO,guida2026realtime}, from the identification of the device-specific response of its pumps and sensors \cite{schena2024reinforcement,hansen2022tdmpc,hansen2024tdmpc2}, the device continuously updates its internal representations through operational trials, progressively improving its capacity to anticipate, navigate, and shape transport structures. The procedure closely resembles how robots are trained to act in their environment, where a model is first trained on a variety of simulations and then refined through physical experience, except that here the environment is the reactor's interior. Couplings between real-time fluid simulation and physical actuation have previously appeared in haptic interfaces, in which a motorized mass reproduces the shifting centre of gravity of a simulated liquid \cite{sagheb2019swish,huang2025haptic}. There, however, the simulation drives the hardware, whereas in an embodied flow device the hardware acts on the real fluid and the model is corrected by its consequences. The objectives of an embodied flow device might be functionals of spatial fields, including internal quantities that lie beyond direct physical sensing, such as product routing, mixing intensity in a given region, or the suppression of local hot spots and thermal gradients.
We propose a prototype of this concept as an optically accessible flow cell actuated through its boundaries, and test it in two demonstrations that use the same cell in different configurations. In the first (Task~I), the device pursues two objectives, tracking a prescribed liquid level and promoting recirculation in a segregated region of the cell. The latter is quantified by the root-mean-square (r.m.s.) vorticity, which is modelled rather than observed. In the second (Task~II), we attempt to solve a problem in which particle formation occurs, aiming to direct the suspended particles towards a specified outlet preferentially. We show that an action-conditioned neural operator forecasts the internal flow fast enough for the device to steer operations toward a given objective, and that the device adapts its response model and its predictive representation from operational experience.
These results pave the way for a new class of embodied unit operations. Finally, we also propose some future improvements to the current architecture.
\section*{Results}
\subsection*{Architecture of an embodied flow device}
\begin{figure}[!htbp]
\centering
\includegraphics[width=\linewidth]{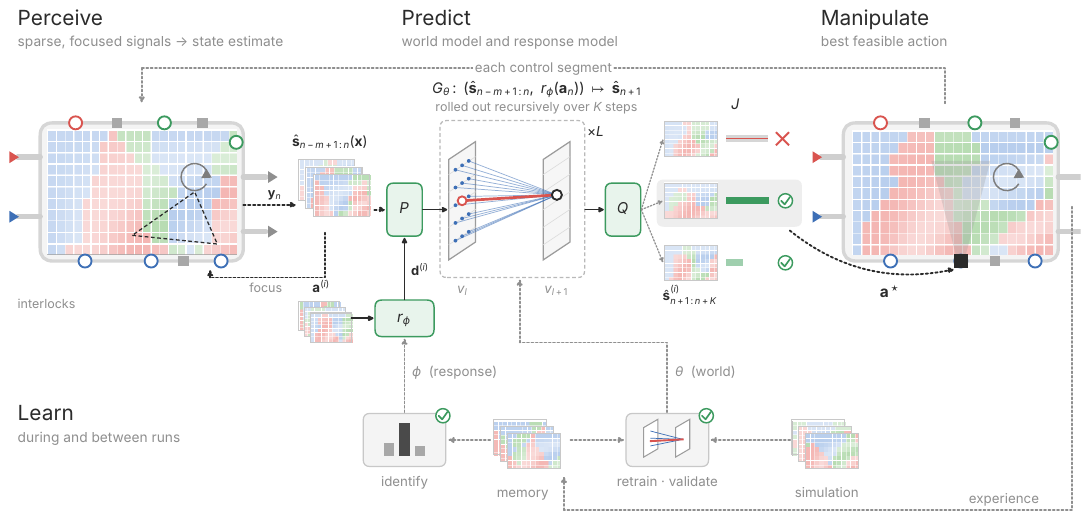}
\caption{\textbf{Conceptual organisation of an embodied flow device.} \textbf{Perceive}: sparse boundary signals $\mathbf{y}_n$ are assimilated into a history of estimated states $\hat{\mathbf{s}}_{n-m+1:n}(\mathbf{x})$, and the estimate may in turn direct where sensing is focused with interlocks guarding the actuators. \textbf{Predict}: each candidate command $\mathbf{a}^{(i)}$, acting on the boundary or within the domain, is mapped by the response model $r_\phi$ to a delivered action $\mathbf{d}^{(i)}$. The world model $G_\theta$, a neural operator with encoder $P$, $L$ processing layers, and decoder $Q$ (a Fourier neural operator in both tasks, see Methods), advances the state (equation~\eqref{eq:world_model_step}) and is rolled out recursively over $K$ steps to give the candidate forecasts $\hat{\mathbf{s}}^{(i)}_{n+1:n+K}$. \textbf{Manipulate}: the forecasts are scored by the objective $J$, infeasible candidates are rejected, and the best feasible command $\mathbf{a}^\star$ is applied. The loop repeats at each control segment. \textbf{Learn}: experience stored in memory is used both to identify the response parameters $\phi$ and to retrain the world-model parameters $\theta$, which are also pre-trained on simulations. Each update is retained only if it passes validation, and learning proceeds both during and between runs.}
\label{fig:algorithm}
\end{figure}

The architecture we propose treats the flow field as the domain within which the device operates, and its actuators and sensors as the body through which the device perceives and interacts. A prediction of the internal flow and the actual actuation planning are therefore two distinct pieces of knowledge the device exploits and adapts to control the outcome of the transformation. In more detail, a world model $G_\theta$ predicts the evolution of the domain under the delivered actions, and a response model $r_\phi$ maps commanded actions to their physical effects. The coupling between the two takes place via four operations: \emph{perceive}, \emph{predict}, \emph{manipulate}, and \emph{learn}, as detailed in Fig.~\ref{fig:algorithm}. Each candidate command is passed through $r_\phi$, and the resulting delivered action enters $G_\theta$ as a boundary condition or source term; the present demonstrations are limited to cases where actions enter through the boundaries. The two representations proceed on different timescales and require different amounts of data. In particular, the body's response is captured by a few interpretable parameters that can be updated with little experience. In contrast, the world model encodes the physics learned from simulation and its refinement is subject to more safety layers. Potentially, the same world model can serve devices with different bodies, each with its own response model.
In the proposed configuration, the world model is an operator on spatial fields,
\begin{equation}
\label{eq:world_model_step}
\hat{\mathbf{s}}_{n+1} = G_\theta\!\left(\hat{\mathbf{s}}_{n-m+1:n}, \, \mathbf{d}_{n-p:n}\right),
\qquad
\mathbf{d}_k = r_\phi(\mathbf{a}_k),
\end{equation}
which receives the estimated states at the $m$ most recent steps and $p+1$ delivered actions, the $p$ preceding ones and the candidate one, and is applied recursively to forecast over a horizon of $K$ steps. In the above, $n$ is the index of the current control step, taken at time $t_n$,  $\hat{\mathbf{s}}_n=\hat{\mathbf{s}}(\mathbf{x},t_n)$ is the estimate of the spatial state at that step (here, the phase volume fraction and velocity fields), the hat denoting a model estimate. The subscript range $n-m+1{:}n$ denotes the sequence of steps from $n-m+1$ to $n$ and $\mathbf{a}_k$ is the action commanded by the planner, which the response model converts into the delivered action. Further, $\mathbf{d}_k$ is the action delivered during the interval $[t_k,t_{k+1}]$, so that $\mathbf d_n$ is the candidate action being evaluated, and $p\geq0$ is the number of past actions supplied to the operator. The response model, instead, is a map on the action space that approximates the actual response of the body, $r(\mathbf{a}_n;\boldsymbol\psi_t)$, whose parameters $\boldsymbol\psi_t$ might change with wear, operating conditions or because of diverse objectives. For each candidate command sequence, the planner evaluates equation~\eqref{eq:world_model_step}, mapping each command to a delivered action and propagating the resulting action through the entire domain. The two maps are learned from different signals, $r_\phi$ from the observed consequences of commanded actions, as in system identification \cite{ljung1999system}, and $G_\theta$ from simulated fields. During operation, the state of $G_\theta$ is corrected, and its parameters are also refined, through the sparse observations $\mathbf{y}=\mathcal{H}(\mathbf{s})+\boldsymbol\epsilon$ that the body provides, as in data assimilation \cite{asch2016data}.
The four operations apply to any combination of sensors and actuators. Perception converts the body's sparse measurements into estimates of the spatial state, which may carry an associated confidence, thereby enabling inference of internal fields. The current estimate could in turn direct where sensing is focused, a capability beyond the scope of the present demonstrations. Prediction rolls the estimated state forward under candidate actions through the composition of response and world models. Manipulation selects and applies an admissible intervention. Interventions can act through the boundaries of the domain or be distributed within it, for instance as electromagnetic body forces, electric currents, or acoustic fields \cite{qian2009magneto,bau2022applications,friend2011microscale}, all of which enter the world model as the source term $\mathcal{S}$ of equation~\eqref{eq:domain} (Methods). Learning updates both representations based on the observed consequences of the operation during and between runs, with each update retained only if it reduces prediction error on held-out data. The mathematical formulation and a detailed description of the model are provided in the Methods section.
\FloatBarrier
\subsection*{Physical realisation}
\begin{figure}[!htbp]
\centering
\includegraphics[width=\linewidth]{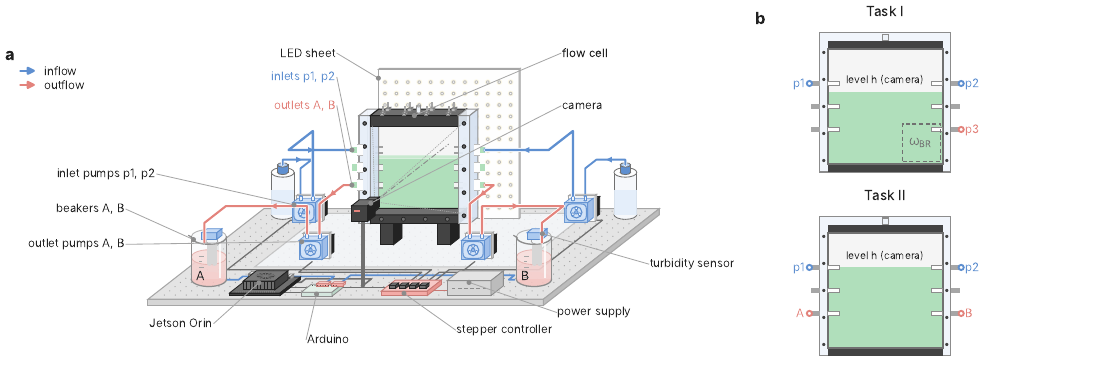}
\caption{\textbf{Physical realisation of an embodied flow device.} (a) Layout of the flow cell, LED backlight, camera, inlet and outlet pumps, collection vessels with turbidity sensors, Jetson Orin, and pump-control hardware. (b) Port configurations of the two tasks. Task~I uses inlets p1 and p2 and outlet p3 to regulate the free-surface level while assigning a model-predicted r.m.s.-vorticity objective to the bottom-right region. Task~II uses two inlets (p1 and p2) and separate outlets A (p4) and B (p3). The controller seeks to direct suspended material towards outlet B while maintaining a prescribed level trajectory. All actuation is through the boundary.}
\label{fig:system}
\end{figure}

We built a physical realisation of the concept as an optically accessible flow cell whose internal domain is observed by a camera and acted upon through independently driven side ports. The experimental arrangement, comprising the backlight, pumps, two collection vessels with turbidity sensors, and the edge-computing and pump-control hardware, is shown in Fig.~\ref{fig:system}a, and the port configurations are shown in Fig.~\ref{fig:system}b.
The same cell is used in two configurations, oriented to different tasks. In Task~I, three pumps inject and remove liquid, two through upper inlets and one through a lower outlet. The pumps regulate the liquid level, while the world model provides a prediction of the recirculation through the r.m.s.\ vorticity in the bottom-right region of the cell (the square root of the area-averaged squared vorticity in that region, see equation~\eqref{eq:vorticity} in Methods). In Task~II, two inlet pumps introduce reacting solutions, and two separately controlled lower outlets are used to direct the suspended reaction product preferentially towards receiver B while following a prescribed level trajectory. In both tasks, physical actions enter through the boundaries, whereas the objectives concern the evolution of the fluid and of the transported material inside the domain. Each task relies on its own world model, trained offline on cell simulations. For Task~I, the world model is a Fourier Neural Operator (FNO) trained on simulations with three actuated ports. In contrast, for Task~II, a similar operator is trained on an expanded set of simulations driven by all four pumps and coupled with an explicit model for particle transport and kinetics.
In the next sections, the Task~I model's forecasting performance is assessed first, before the two tasks are presented in turn.
\subsection*{Forecasting the internal flow}
The world model is an action-conditioned FNO \cite{Li2021FNO} trained on 100 two-dimensional volume-of-fluid simulations of the cell \cite{Hirt1981,roenby2016computational}, each starting from an initial fill level and driven by a different, temporally oscillating history of inlet and outlet flows (Methods). It acts directly on the 36,848 cells of the simulation mesh and describes two variables simultaneously, the liquid volume fraction and the velocity in the domain. Given the three most recent fields, together with the prescribed boundary flows, it forecasts the change to the next field, \SI{50}{ms} ahead, and can be rolled forward to evaluate candidate actions. The model therefore provides access to recirculation structures and internal velocities that are invisible to the camera. The accuracy of the Task~I model was assessed offline, before deployment, on 15 simulated cases withheld from gradient-based training (the validation set in Methods).
Over lead times of 50–300 ms, which cover the six recursive 50 ms steps used during training and validation, the operator reaches a relative velocity error of 5\% at 300 ms across the 15 held-out cases. Rolled forward over the full 3 s planning horizon (60 steps), its mean relative error on the same cases is 17 \%. The operator also advances the solution approximately 2.4 × 10³ times faster than the volume-of-fluid solver, comparing wall-clock time per simulated second on one GPU with that on one CPU core. The Task II operator, assessed on 23 independent test cases, reaches a normalised field error (the L2 norm of the forecast error divided by that of the simulated field, averaged over the predicted channels) of 0.41 after one step and 0.70 at the end of the 3 s planning horizon, with an end-of-horizon level error of 0.28 mm.
\subsection*{Task I: simultaneous optimisation of level and local recirculation}
\begin{figure}[!htbp]
\centering\includegraphics[width=.94\linewidth,height=0.72\textheight,keepaspectratio]{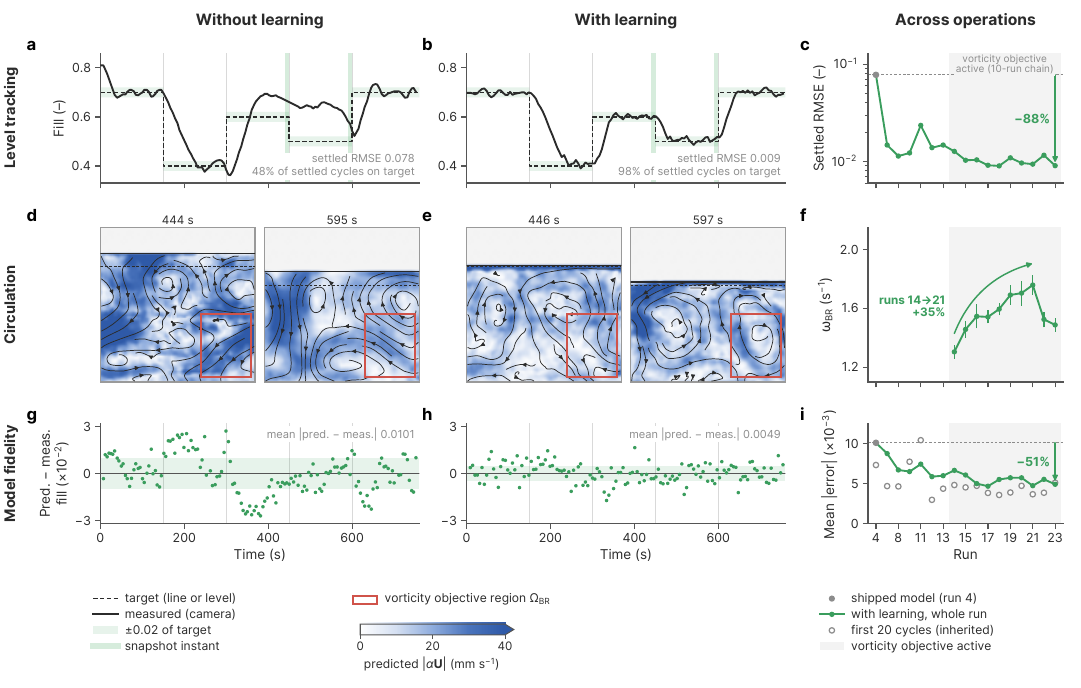}
\caption{\textbf{Closed-loop level tracking, predicted vorticity, and learning in Task~I.} \textbf{a,b}, Prescribed fill fraction (dashed) and camera-measured fill fraction (black) for an operation with the initial model and an empty adaptation memory (run~4) and a later operation after 19 runs of physical experience (run~23). The shaded band marks $\pm0.02$ about the target, and the vertical green bands mark the snapshot times. The settled RMSE and on-target fraction shown in each panel apply to that individual operation. \textbf{c}, Settled fill-fraction RMSE across operations. \textbf{d,e}, Model-predicted liquid-phase velocity magnitude $|\alpha\mathbf{u}|$ and streamlines at the indicated times in the two operations. Red boxes mark the bottom-right objective region $\Omega_{\rm BR}$. \textbf{f}, Model-predicted r.m.s.\ vorticity $\omega_{\rm BR}$ across operations. \textbf{g,h}, Difference between the predicted and camera-measured fill fraction in the two operations. Annotations give the mean absolute difference. \textbf{i}, Mean absolute fill-fraction prediction error across operations. Open circles show the first 20 cycles, and green markers show the whole operation. Grey shading in \textbf{c,f,i} identifies the final ten-operation chain with the vorticity objective active. Internal velocities and vorticity are model predictions, invisible to the camera.}
\label{fig:learning}
\end{figure}

The first task evaluated the ability of the framework to pursue two objectives, one assessed exclusively through the world model (the r.m.s.\ vorticity, used as a measure of recirculation) and the other described by both the model and camera observations. The task also assessed the framework's ability to learn across experiments by refining the world model and improving its responses.
In detail, we tested the capacity of the device to track the evolution of a pre-established liquid-level trajectory and to maximise the model-predicted r.m.s.\ vorticity in a segregated region of the cell, namely its bottom-right corner. Two upper inlets and one lower outlet were actuated through stepper-driven peristaltic pumps that inject and remove liquid. At each cycle, the controller received a camera-derived fill fraction, forecast the response to sampled pump commands over a \SI{3}{s} horizon, and executed the selected pulse subject to flow and fill constraints.
The campaign comprises 23 operations and 2,597 control cycles, of which 17 operations satisfy the completeness and camera-calibration criteria. Under an unchanged camera calibration, introducing memory reduced the settled fill-fraction RMSE from 0.078 to 0.009, a reduction of \SI{88}{\percent}, and increased the fraction of settled cycles within $\pm0.02$ of the target from \SI{48}{\percent} to \SI{98}{\percent}. Over the final chain of ten operations, the mean settled fill-fraction RMSE was 0.010 (Fig.~\ref{fig:learning}a--c).
The predicted velocity fields and streamlines show the emergence of a more localised recirculation pattern within the target region after learning. The model-predicted r.m.s.\ vorticity increased progressively by \SI{35}{\percent} between operations 14 and 21, followed by a slight decrease in the final two operations (Fig.~\ref{fig:learning}d--f). The planner trades recirculation for tracking whenever the level departs from its target. The decrease in the final two operations is therefore compatible with good operation, as level tracking over the final chain remained at a mean settled RMSE of 0.010. We note that the increase in vorticity is a model prediction, and the planner could favour commands for which the operator overestimates recirculation. The methods section describes how the formulation limits this and what it leaves unchecked. The maximum model-predicted r.m.s.\ vorticity was validated against the volume-of-fluid solver.
The camera sees only the liquid level, the only image-derived quantity used for control and learning. The optimisation of the vorticity therefore rests mainly on the world model we initially provided, which is updated over time. The level measured by the camera is used both to identify the response of the pumps and to update the neural operator (Fig.~\ref{fig:learning}g--i). A detailed description is provided in the Methods section.
\subsection*{Task II: preferential product routing}
\begin{figure}[h!]
\centering
\includegraphics[width=\linewidth,height=0.72\textheight,keepaspectratio]{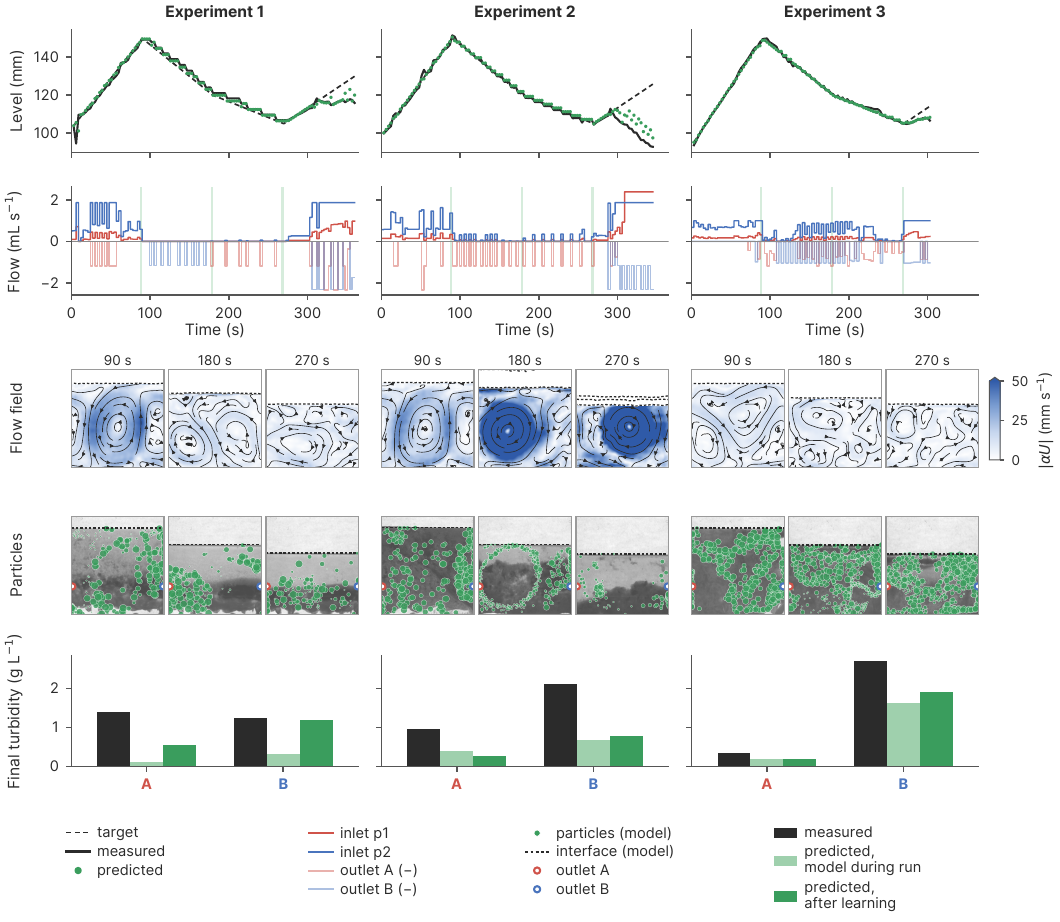}
\caption{\textbf{Preferential product routing in Task~II.} Columns show experiments 1--3. From top to bottom: prescribed liquid level (dashed), camera-measured level (black), and predicted level (green markers). Inlet and outlet flow histories (outflows plotted as negative). Model-predicted liquid-phase velocity magnitude $|\alpha\mathbf{u}|$ and streamlines at 90, 180, and \SI{270}{s}. Camera images with model-predicted particle parcels (green circles), the predicted interface (dashed), and outlet positions A and B (red and blue circles). Endpoint concentrations in receivers A and B. Black bars show measured endpoint concentrations, light-green bars show predictions from the model used during the experiment ($\boldsymbol\vartheta_0$, $\boldsymbol\vartheta_1$, and $\boldsymbol\vartheta_2$ for experiments 1--3), and dark-green bars show predictions after learning ($\boldsymbol\vartheta_3$, fitted after the campaign). The endpoint measurements and corresponding concentration selectivities are reported in Table~\ref{tab:routing}.}
\label{fig:routing}
\end{figure}

The second task still has to follow the prescribed trajectory for the level, but it has a different second objective. It tests whether the same architecture can manipulate a reacting, transported material. Two inlet pumps introduce aqueous solutions of iron(III) chloride (\SI{0.02}{\molar}, pump p2) and iron(II) sulfate (\SI{0.04}{\molar}, pump p1), at a nominal delivered volumetric flow ratio of 4:1 that gives the 2:1 molar ratio of Fe$^{3+}$ to Fe$^{2+}$ required for magnetite, into a mixture initially made basic (pH~13) with sodium hydroxide.
The iron salts react within the cell to form suspended magnetic iron-oxide particles, quantified below as magnetite-equivalent mass, and two independently driven lower outlets discharge into receivers A and B. In this case, the hardware also comprises two turbidity sensors that monitor the receivers to quantify the solids collected in each.
The outlet pumps are free to decide when to eject the mixture, under the following constraints:
\begin{itemize}
\item The liquid level must follow a prescribed piecewise-linear trajectory over a run of up to \SI{360}{s}.
\item The two outlets open one at a time, so in each segment, liquid leaves through at most one outlet, and routing reduces to choosing that outlet and its rate.
\item In experiment~3, both outlets stay closed during the first \SI{60}{s}, while the first precipitate forms.
\item The volume discharged into each receiver must follow a prescribed delivery schedule, and the two receivers must collect similar volumes. Both requirements are enforced through penalties in the planner objective (Methods).
\end{itemize}
At each \SI{3}{s} segment, the planner simulates up to 14 feasible candidate actions on the GPU while the pumps execute the previous one, with a median planning time of 1.3--\SI{1.6}{s} per decision. The planner explicitly favours delivery of the predicted product to outlet B to maximise turbidity in receiver B and minimise it in receiver A, while respecting constraints on delivered volume, inlet chemistry, and pump operation. Candidate interventions are evaluated through the forecast velocity field, Lagrangian particle parcels, a model of outlet capture, and the competing level and delivery objectives.
The terminal concentrations are similar at the two receivers in experiment~1 and show increasingly preferential delivery to the target receiver in experiments 2 and 3 (Fig.~\ref{fig:routing} and Table~\ref{tab:routing}). The concentrations at A and B are 1.40 and \SI{1.25}{g.L^{-1}} in experiment~1, 0.97 and \SI{2.11}{g.L^{-1}} in experiment~2, and 0.34 and \SI{2.70}{g.L^{-1}} in experiment~3, giving ratios $C_B/C_A$ of 0.89, 2.19, and 7.94. This ratio, the concentration selectivity $S_C$, is 1 when both receivers are equally concentrated and exceeds 1 when the product is preferentially delivered to the target receiver~B. The camera-measured level followed the prescribed trajectory, with RMSEs of 3.6, 8.1, and \SI{1.5}{mm} in experiments 1--3, evaluated at the end of each executed segment. In experiment~2 this error was \SI{1.3}{mm} up to \SI{300}{s}. It grew in the final segments, during which the level fell below the target, even though both inlets were commanded at their limits, until the operator stopped the run.
\begin{table}[t]
\centering\small
\caption{\textbf{Endpoint comparison of the particle-routing experiments.} Runs ended at different times: experiment~1 ran for the full \SI{360}{s} (120 segments of \SI{3}{s}), experiment~2 was stopped by the operator when the level drifted from the target even with both inlets at their limits, and experiment~3 was stopped according to a given threshold related to the delivered-volume deficit (Methods). $S_C=C_B/C_A$ is the concentration selectivity, and $\hat\chi_B=M_B/(M_A+M_B)$, with $M_j=C_j\,(V_j^0+V_j)$, is the estimated product-mass share at B among the two collected streams. Each receiver initially holds a volume $V_j^0$ of water, which keeps its turbidity sensor wetted.}
\label{tab:routing}
\setlength{\tabcolsep}{5pt}
\begin{tabular}{@{}lrrrrrrrr@{}}
\toprule
Run & End (s) & $V^0$ (mL) & $V_A$ (mL) & $V_B$ (mL) & $C_A$ (g/L) & $C_B$ (g/L) & $S_C$ & $\hat\chi_B$ \\
\midrule
1 & 360 & 150 & 120 & 120 & 1.398 & 1.245 & 0.89 & 0.47 \\
2 & 345 & 150 & 123 & 118 & 0.966 & 2.112 & 2.19 & 0.68 \\
3 & 348 & 150 & 121 & 115 & 0.340 & 2.700 & 7.94 & 0.89 \\
\bottomrule
\end{tabular}
\end{table}
Over the three experiments, the concentration selectivity rose from near parity ($S_C=0.89$) to a strong preference for the target receiver ($S_C=7.94$). Between experiments, the flow fields cached during each run were reused to identify the parameters that govern the transport of the product and the response of the sensors, including particle settling and dispersion, the rate and depth of product formation, the effective hydroxide inventory, outlet capture, and the gain and lag of the turbidity sensors. The pump gains were taken from a check performed before each run (outlet pumps only in experiment~3). Experiment~1 used the prior parameters $\boldsymbol\vartheta_0$, experiment~2 used $\boldsymbol\vartheta_1$, fitted on experiment~1, and experiment~3 used $\boldsymbol\vartheta_2$, fitted on experiments 1 and 2.
\FloatBarrier
\section*{Discussion}
In this work, we introduced the concept of embodied flow devices, systems that treat the processed fluid as the domain to be predicted and manipulated, and their actuators and sensors as a physical body whose response is itself learned. Keeping these two representations separate allows the device to retain a spatially resolved description of its physical environment. At the same time, the device-specific calibration offsets and mechanical drift are absorbed by the response model. In more detail, the two representations are learned from different evidence and change on different timescales, and the available sensors determine which of them can be corrected from data. This is where the concept departs from existing paradigms. Conventional process control regulates measured, lumped variables \cite{bequette2023process}, while self-driving laboratories select the next experiment based on the endpoint measurements of the previous one \cite{abolhasani2023rise,tom2024self}. In contrast, an embodied flow device pursues objectives defined over unmeasured internal transport fields in a single operation and retains memory of its operation across runs. In this sense, the architecture extends the closed-loop digital twin \cite{kapteyn2021predictive,chakraborty2021digital} to spatially resolved multiphase flows, and brings planning with learned world models \cite{ha2018world,hansen2024tdmpc2} to a physical process whose state is a field.
The current architecture can be improved in several directions. First, the body of the present prototype acts on the flow only through the boundaries of the cell. Distributed internal actuation, such as magnetohydrodynamic, electrokinetic or acoustofluidic forcing \cite{qian2009magneto,bau2022applications,friend2011microscale}, would allow the device to act directly on the internal structures. Such actuators enter the world model through the source term $\mathcal{S}$ in equation~\eqref{eq:domain}, together with a corresponding response model, provided that their effects are represented in the training data and validated. Second, the internal fields the device optimises are, at present, model predictions. Internal diagnostics such as particle image velocimetry, combined with data assimilation \cite{asch2016data} and with sensor placement directed by the current state estimate, would allow the predicted fields to be verified during operation. Finally, the planner should be able to recognise when a candidate action takes the world model outside the range in which it is reliable. Operators informed by physics or sparse observations \cite{zhu2023reliable}, trained on three-dimensional data and equipped with calibrated uncertainty estimates, would allow the planner to discount such actions. Taken together, these extensions would turn field-level objectives into measured outcomes, which is a prerequisite for processes with variable feedstocks, such as the chemical recycling of polymers or the processing of biogenic streams.

\FloatBarrier

\clearpage
\section*{Methods}

\subsection*{Device}
The flow cell (nominal internal dimensions $200\times200\times20$\,mm) has three ports on each side, at heights of 60, 100, and \SI{140}{mm}, and is imaged under LED backlight by a camera (IMX296 Mono USB 3.0 UVC Camera, Arducam Technology Co., Limited, Nanjing, China) (Fig.~\ref{fig:system}). Peristaltic pumps driven by stepper motors, calibrated in millilitres per revolution, are commanded from an NVIDIA Jetson Orin Nano 8GB board (6-core Arm Cortex-A78AE CPU and 1024-core Ampere GPU, NVIDIA Corporation, Santa Clara, CA, USA) interfaced with a 32-bit microcontroller mainboard (BIGTREETECH Octopus V1.1, Shenzhen Big Tree Technology Co., Ltd., Shenzhen, China) running Klipper firmware. Each pump performs a finite trapezoidal stepper move sized to deliver the commanded volume within one segment. Its flow-versus-speed table was derived from the camera-measured rise in water level in dyed water. In Task~II, p1 and p2 are the left and right upper inlets (iron(II) and iron(III) solutions), and p3 and p4 are the right and left lower outlets, which feed receivers B and A, respectively. The camera gives the free-surface height $h$, which is normalised in Task~I to the fill fraction $f=h/H$, with $H=\SI{200}{mm}$. Each image is undistorted (using the OpenCV library \cite {opencv_library}) and rectified onto the cavity plane using the homography of the four cavity corners (\SI{8}{px.mm^{-1}}). The level is located on the mean intensity profile over the central \SI{60}{\percent} of the cavity width, as the step to darker liquid below the interface or, when this is absent, as the dark meniscus band, within $-15$ to $+\SI{25}{mm}$ of the previous level. The reported level is the median over 12 frames and carries a confidence flag. Only high-confidence readings are assimilated, and inflow is blocked at the maximum fill. In Task~II, liquid volume and level are related by an effective coefficient $A_{\rm eff}=\SI{1.333}{mL.mm^{-1}}$, the product of the camera-calibrated free-surface width (\SI{222.1}{mm}) and an assumed liquid gap of \SI{6}{mm}. This coefficient is derived from the camera calibration, and its uncertainty is estimated at \SI{10}{\percent}. Pump gains and modelled delivered volumes inherit its error, whereas the measured concentrations and $S_C$ are unaffected.

Two turbidity sensors (Keyestudio V1.0, read by an Arduino Uno through a 10-bit converter) monitor sample lines from receivers A and B. The sensor voltage $V$ is converted to concentration by interpolating linearly in $\ln V$ between three magnetite standards (0, 11.5, and \SI{23}{g.L^{-1}}). Readings darker than the darkest standard are rejected. Before each run, the clear-water voltage at each receiver, averaged over \SI{2}{s}, is used to rescale the readings to account for drift in fouling, LED output, and placement, and the reading at the start of the chemical run is subtracted as a tare. Concentrations are therefore magnetite-equivalent. 

\subsection*{Domain, body, and observation model}

We formalise the embodied flow device as a coupled dynamical system defined over two physical spaces: the fluid domain $\Omega \subset \mathbb{R}^d$ and the actuator/sensor configuration space of the physical body.

\paragraph{Domain model (fluid-field dynamics).}
The true distributed physical state $\mathbf{s}(\mathbf{x}, t) \in \mathcal{W}(\Omega; \mathbb{R}^{d_s})$ (in this case phase volume fraction and velocity fields) is governed by infinite-dimensional continuum transport:
\begin{align}
    \partial_t \mathbf{s} &= \mathcal{N}(\mathbf{s}) + \mathcal{S}(\mathbf{s}, \mathbf{d}_t), \quad \mathbf{x} \in \Omega, \label{eq:domain} \\
    \mathcal{B}(\mathbf{s}) &= \mathbf{b}(\mathbf{d}_t), \quad \mathbf{x} \in \partial\Omega, \label{eq:pde_boundary}
\end{align}
where $\mathcal{N}$ represents the nonlinear differential transport operators, $\mathcal{S}$ represents an implementable internal distributed source term, or terms, and $\mathcal{B}, \mathbf{b}$ govern boundary flux conditions actuated through ports $\partial\Omega$. Here, $\mathbf{d}_t \in \mathcal{D}$ denotes the delivered physical action, and $\mathcal W$ is a space of $d_s$-component fields on $\Omega$. In both tasks, $d=2$ and $\mathbf s=(\alpha,\mathbf u)$, with $\alpha$ the liquid volume fraction (Task~II represents it as $(\alpha,\alpha\mathbf u)$).

Because high-fidelity numerical integration of Eqs.~\eqref{eq:domain}--\eqref{eq:pde_boundary} is computationally prohibitive in real time, the device maintains a learned continuous \emph{world model} $G_\theta: \mathcal{W}^m \times \mathcal{D}^{p+1} \to \mathcal{W}$. Parameterised as a neural operator, more specifically an FNO, $G_\theta$ advances a temporal window of $m$ states under the delivered action trajectory:
\begin{equation}
    \hat{\mathbf{s}}_{n+1} = G_\theta\left(\hat{\mathbf{s}}_{n-m+1:n}, \, \mathbf{d}_{n-p:n}\right) = \hat{\mathbf{s}}_n + \Delta_\theta\left(\hat{\mathbf{s}}_{n-m+1:n}, \, \mathbf{d}_{n-p:n}\right),
\end{equation}
the incremental form of equation~\eqref{eq:world_model_step},
enabling recursive $K$-step forward rollouts faster than physical transport.

For Task~II, the fluid state is augmented with auxiliary variables, $\mathbf z_n=(\mathbf s_n,\boldsymbol\zeta_n)$, where $\boldsymbol\zeta_n$ collects the dissolved iron and hydroxide inventories, the positions and masses of the product parcels, the floor deposit, the volumes and product delivered to the receivers, and the lagged sensor states. The neural operator advances $\mathbf s_n$, and the explicit model described below advances $\boldsymbol\zeta_n$ under the same delivered actions. The auxiliary quantities are computed outside the operator because they are inexpensive to compute for the given system. 

\paragraph{Body model (actuation response).}
The device interacts with the fluid through physical actuators subject to mechanical constraints and calibration offsets. Let $\mathbf{a}_t \in \mathcal{A}$ denote the commanded control vector. The actuation-response model $r(\cdot; \boldsymbol{\psi}_t): \mathcal{A} \to \mathcal{D}$ maps commanded inputs to delivered actions:
\begin{equation}
    \mathbf{d}_t = r\left(\mathbf{a}_t; \boldsymbol{\psi}_t\right) \approx r_\phi(\mathbf{a}_t) = \mathbf{g}_t \odot \mathbf{a}_t,
\end{equation}
where $\boldsymbol{\psi}_t$ represents the true, slowly drifting physical parameters of the hardware body, and $r_\phi$ is its low-dimensional learned parameterisation with gains $\mathbf{g}_t$. In the present demonstrations, $\mathbf a$ and $\mathbf d$ denote the commanded and delivered volumetric pump flows (\si{mL.s^{-1}}), and the gains are positive and dimensionless. Pump limits, interlocks, and planner constraints each restrict the admissible commands. With $\Phi_T$ the physical state-transition map over a horizon $T$ and $\mathcal U_T$ the set of admissible command trajectories, the attainable states
\begin{equation}
    \mathcal{R}_T(\mathbf{s}_0) = \left\{ \Phi_T\left(\mathbf{s}_0; \, r(\mathbf{a}(\cdot); \boldsymbol{\psi})\right) : \mathbf{a}(\cdot) \in \mathcal{U}_T \right\}
\end{equation}
are bounded by the body's mechanical capability. Here, three or four boundary pumps restrict the attainable interventions to a few directions.

\paragraph{Observation model and virtual sensing.}
Physical sensors provide sparse, localised, and noisy measurements $\mathbf{y}_t \in \mathbb{R}^{d_y}$ through an observation operator $\mathcal{H}: \mathcal{W}(\Omega) \to \mathbb{R}^{d_y}$:
\begin{equation}
    \mathbf{y}_t = \mathcal{H}(\mathbf{s}_t) + \boldsymbol{\epsilon}_t, \quad \boldsymbol{\epsilon}_t \sim \mathcal{N}(\mathbf{0}, \boldsymbol{\Sigma}_y).
\end{equation}
Here $\mathbf y$ comprises the camera level and, in Task~II, the two receiver turbidity readings. The latter depend on the auxiliary state so that for Task~II the observation operator acts on $\mathbf z_n$, $\mathbf y_n=\mathcal H(\mathbf s_n,\boldsymbol\zeta_n)+\boldsymbol\epsilon_n$. Since $\mathcal{H}$ observes internal recirculation and reaction fronts at most indirectly through $\mathbf{y}_t$, the world model $G_\theta$ supplies a model-based estimate of these hidden internal fields. Objective functionals $J(\hat{\mathbf{s}}_{n+1:n+K})$ can thus be formulated directly on unmeasured, latent internal structures predicted over the planning horizon. We note that a level observation constrains only the liquid inventory, so a more accurate velocity field requires evidence beyond a lower level-prediction error. 

\subsection*{Task I world model and control}
The world model was trained on 100 two-dimensional volume-of-fluid simulations \cite{Hirt1981} (performed with OpenFOAM 2406 \cite{weller1998tensorial,roenby2016computational}) of the fluid region ($200\times200\times20$\,mm, empty front and back patches), with the two upper inlet ports and the lower right outlet port driven by oscillating velocities up to \SI{0.424}{m.s^{-1}} (\SI{180}{mL.min^{-1}} through \SI{3}{mm} tubing), fields $(\alpha,u_x,u_y)$ saved every \SI{0.05}{s} over \SI{4}{s}, and various initial fill fractions. The empty front and back patches make the simulations two-dimensional. The latter limits the model's accuracy because the model omits friction on the front and back walls of the physical cell. The cases were split 85/15 with 85 used to train an FNO,  $G_\theta$  \cite{Li2021FNO} that from $m=3$ past states and the current delivered action ($p=0$) predicts the \SI{50}{ms} increment,
\begin{equation}
\label{eq:wm}
\begin{aligned}
 \hat{\mathbf{s}}_{n+1}
 &=G_\theta\!\left(\hat{\mathbf{s}}_{n-m+1:n},\,r_\phi(\mathbf{a}_n)\right)\\
 &=\hat{\mathbf{s}}_{n}+\Delta_\theta\!\left(\hat{\mathbf{s}}_{n-m+1:n},\,r_\phi(\mathbf{a}_n)\right),
\end{aligned}
\end{equation}
applied recursively for multi-step forecasts, and is trained on
\begin{equation}
\label{eq:wmloss}
 \mathcal{L}_{\rm WM}=5\,\mathcal{L}_\alpha+\mathcal{L}_{u}+50\,\mathcal{L}_{\rm inv}+2\,\mathcal{L}_{\rm int}
\end{equation}
(liquid fraction, velocity, liquid inventory, and interface errors), with \SI{1}{\percent} input noise, a rollout curriculum from one to six steps, and AdamW \cite{loshchilov2019decoupled} for 80 epochs (learning rate $2\times10^{-4}\to10^{-5}$). Final six-step validation errors: $\mathcal{L}_\alpha=9.6\times10^{-3}$, $\mathcal{L}_u=0.76$, $\mathcal{L}_{\rm inv}=8.2\times10^{-6}$.Candidates are evaluated over the \SI{3}{s} horizon by applying the operator recursively at its native \SI{50}{ms} step (60 steps), with the objective evaluated at $K=15$ instants spaced \SI{0.2}{s} apart.
The controller minimises level error and rewards the vorticity in the bottom-right region,
\begin{equation}
\label{eq:vorticity}
 \wbr=\left[\frac{1}{|\Omega_{\rm BR}|}\int_{\Omega_{\rm BR}}\left(\frac{\partial u_y}{\partial x}-\frac{\partial u_x}{\partial y}\right)^{2}\mathrm{d}A\right]^{1/2},
\end{equation}
\begin{equation}
\label{eq:costI}
 J_{\rm I}=\frac{1}{K}\sum_{k=1}^{K}\left[\left(\frac{\hat f_{n+k}-f^{\rm ref}_{n+k}}{\sigma_f}\right)^{2}-\lambda\,\chi\!\left(\hat f_{n+k}-f^{\rm ref}_{n+k}\right)\frac{\hat\omega_{{\rm BR},n+k}}{\omega_{\rm s}}\right],
\end{equation}
with a gate $\chi\in[0,1]$ that suppresses the reward at large level error, normalisation scales $\sigma_f$ (fill fraction) and $\omega_{\rm s}$ (\si{s^{-1}}), and a weight $\lambda\geq0$. The quantity $\wbr$ indicates vorticity in the bottom-right selected area. The operator is updated online by back-propagating the error of the predicted level
\begin{equation}
\label{eq:levelfromalpha}
 \hat h_n=\frac{1}{W}\sum_{c}\hat\alpha_{n,c}\,A_c,\qquad W=\SI{200}{mm},
\end{equation}
where $A_c$ is the in-plane area of cell $c$, so that $\hat h_n$ is the inventory-equivalent height of the two-dimensional domain, equal to the camera height for a flat interface, against the camera \cite{lu2021learning,zhu2023reliable}, with separate learning rates for the gains and $\theta$. An update is kept only if it lowers the recent one-pulse-ahead prediction error. We note that since $\hat h_n$ constrains only an integral of $\alpha$, the velocity field is left largely unconstrained by these updates. 

\subsection*{Task II world model  and control} 

The second task couples a neural operator for the fluid motion with an explicit model for product formation, particle transport, and collection. A similarly structured FNO \cite{Li2021FNO} predicts $(\alpha,\alpha u_x,\alpha u_y)$ at intervals of \SI{0.2}{s} on a $100\times80$ grid with \SI{2}{mm} spacing. Its inputs comprise eight previous states and flow histories, the candidate flows, the coordinates, a fluid mask, and the fill fraction. The architecture uses 64 input channels, a width of 64, and four Fourier blocks with $16\times16$ modes, giving 16.8 million parameters. Training uses 230 volume-of-fluid simulations, divided into 183 training, 24 validation, and 23 test cases, with 38,247 windows and ten-step rollouts.

The grid covers the central \SI{160}{mm} of the cavity. The side ports are represented within this domain by inlet plumes at $x=33$ and \SI{167}{mm} and outlet sinks at $x=22$ and \SI{178}{mm}, at a height of \SI{49}{mm}. Delivered flows are clipped to and normalised by the training maximum of \SI{3.33}{mL.s^{-1}}. During operation, the operator weights remain fixed and velocity is recovered as
\begin{equation}
 \hat{\mathbf u}=
 \begin{cases}
  (\alpha\mathbf u)/\alpha, & \alpha>0.05,\\
  \mathbf 0, & \alpha\leq0.05.
 \end{cases}
\end{equation}
After each segment, the camera level defines a flat liquid surface in the newest $\alpha$ field and resets the model volume to $A_{\rm eff}h$. The weighted-velocity channels and earlier history frames are retained. This correction updates the liquid inventory and changes the recovered velocity wherever $\alpha$ changes.

Dissolved Fe$^{3+}$, Fe$^{2+}$, and OH$^-$ are represented by well-mixed inventories. The initial hydroxide amount is $n_{\mathrm{OH}^-}(0)=c_{\rm OH}\beta V_0$, where $c_{\rm OH}=\SI{0.1}{\molar}$, $V_0=A_{\rm eff}h_0$, and $\beta$ scales the effective initial inventory. Magnetite-equivalent product forms according to
\begin{equation}
 2\mathrm{Fe}^{3+}+\mathrm{Fe}^{2+}+8\mathrm{OH}^-
 \rightarrow\mathrm{Fe}_3\mathrm{O}_4+4\mathrm{H}_2\mathrm O.
\end{equation}
At each $\Delta t=\SI{0.2}{s}$ step, the available reactants and the formation rate $k_f$ determine the product amount,
\begin{equation}
\label{eq:formation}
 \Delta n_{\rm ox}
 =
 \left(1-\e^{-k_f\Delta t}\right)
 \min\left(
 \frac{n_{\mathrm{Fe}^{3+}}}{2},
 n_{\mathrm{Fe}^{2+}},
 \frac{n_{\mathrm{OH}^-}}{8}
 \right).
\end{equation}
The exponential factor sets the fraction of the stoichiometrically available product formed during the step. Incoming solutions first replenish the inventories after flushing the \SI{3}{mL} of water in each inlet line. Formation then consumes the reactants in the ratio $2{:}1{:}8$, and discharge removes the dissolved species in proportion to the volume leaving the cell.

The product is represented by parcels released near the two inlet plumes. Their amounts follow the relative volumes of incoming iron solution, with equal allocation during precipitation sustained by stored reactants. Release positions lie within $\pm\SI{4}{mm}$ of each plume axis and at depths drawn uniformly between \SI{2}{mm} and $\max(d_p,\SI{3}{mm})$ below the surface. This couples a global formation model to an assumed spatial distribution of the resulting product.

Each parcel is transported by the predicted velocity, a settling velocity $w_s$, and a dispersion coefficient $D$,
\begin{equation}
\label{eq:parcel}
 \mathrm d\mathbf X_i
 =
 \left[\hat{\mathbf u}(\mathbf X_i,t)-w_s\mathbf e_y\right]\mathrm dt
 +\sqrt{2D}\,\mathrm d\mathbf W_i.
\end{equation}
The equation is integrated using two Euler--Maruyama substeps of \SI{0.1}{s} each. Parcel positions are clipped to the walls and \SI{0.5}{mm} below the surface, and parcels reaching the bottom \SI{1}{mm} enter a permanent deposit.

An open outlet captures product within a radius $r_c=\SI{9}{mm}$. During each substep, the transferred fraction is
\begin{equation}
\label{eq:capture}
 p_{ij}
 =
 \mathbf 1_{\{\|\mathbf X_i-\mathbf x_j\|<r_c\}}
 \left[
 1-\exp\left(
 -\frac{\eta q_j^{\rm eff}\delta t}{V_z}
 \right)
 \right],
 \qquad
 V_z=\pi r_c^2\times\SI{6}{mm}=\SI{1.53}{mL}.
\end{equation}
Here $\eta$ sets the effective capture rate. The receiver gains $p_{ij}m_i$, and the parcel retains $(1-p_{ij})m_i$, preserving their combined product. A ceiling of 6,000 parcels retains the heaviest parcels and rescales their amounts to preserve the total suspended product. Candidate actions share the same random realisations within each decision.

Receiver concentration follows the accumulated product and liquid volume, while a first-order response describes the turbidity sensors,
\begin{equation}
\label{eq:sensor}
 C_j^{\rm mod}=\frac{M_j^{\rm rec}}{V_j^0+V_j^{\rm del}},
 \qquad
 \tau\frac{\mathrm d\tilde C_j}{\mathrm dt}
 =C_j^{\rm mod}-\tilde C_j,
 \qquad
 \hat y_j=G_j\tilde C_j.
\end{equation}
Product amounts are converted to grams using \SI{0.23153}{g.mmol^{-1}}, and receiver volumes are converted to litres. The receivers and sensor states start at zero product concentration. The fitted gains $G_j$ represent the combined response of formation, capture, and sensing.
The controller selects one constant pump command for each \SI{3}{s} segment and forecasts its consequences over 15 model steps. A complete run comprises 120 segments. Experiment~2 ended at \SI{345}{s} through operator intervention, and experiment~3 ended at \SI{348}{s} when the inlet observer detected a delivered-volume deficit above \SI{60}{\percent} for two successive segments.
Candidate actions combine an outlet choice, an outlet rate, a total inflow, and an iron-feed split. They are enumerated in a fixed order, and the first 14 that satisfy the hard constraints are rolled out. Since the order is fixed, candidates that open the target outlet can be excluded when earlier candidates fill this quota. The inflow replaces the discharged liquid and moves the level towards its target,
\begin{equation}
\label{eq:inflow}
 Q^{\rm in}
 =
 \sigma\max\left[
 0,
 \sum_{j\in\mathcal O}g_jq_j^{\rm cmd}
 +A_{\rm eff}\frac{h^{\rm ref}(t+T)-h(t)}{T}
 \right],
 \qquad
 \sigma\in\{0.85,1,1.2\}.
\end{equation}
The delivered Fe(III) share is sampled around the nominal value of $4/5$, and the pump gains convert the resulting delivered flows into commands.
The selected action minimises
\begin{equation}
\label{eq:totalcost}
 J=
 4J_{\rm route}+2J_{\rm value}+J_{\rm level}
 +2J_{\rm vol}+4J_{\rm bal}
 +0.5J_{\rm ratio}+0.15J_{\rm switch}+2J_{\rm base}.
\end{equation}
The routing terms reward product captured at B and product positioned near B,
\begin{equation}
\label{eq:routingcost}
 J_{\rm route}
 =-\frac{\Delta\hat M_B-\Delta\hat M_A}{M},
 \qquad
 J_{\rm value}
 =-\frac{1}{M}\sum_i m_i
 \left[\e^{-d_{iB}/\ell}-\e^{-d_{iA}/\ell}\right],
\end{equation}
where $\ell=\SI{35}{mm}$ and $M$ is a common positive product scale across candidates. The remaining terms penalise level error, deviations from the delivery schedule $S(t)=\SI{120}{mL}\,\mathrm{clip}\bigl[(t-\SI{60}{s})/\SI{291}{s},0,1\bigr]$, which sets the target volume of each receiver, unequal receiver volumes, departures from the commanded $2{:}1$ iron molar ratio, direct outlet switching, and iron feeding under limited hydroxide availability. The objective therefore combines preferential capture with level, delivery, and chemical requirements.

\subsection*{Learning between experiments}

Between experiments, the recorded experience is used to update the effective parameters
\[
 \boldsymbol\vartheta=
 (w_s,D,\eta,k_f,G_A,G_B,\tau,\beta,d_p),
\]
which describe settling, dispersion, capture, formation, sensing, hydroxide availability, and product-release depth. Recorded commands are replayed on cached operator fields, using the pump-check gains and camera-level corrections.

The fitting objective combines level-change and turbidity residuals,
\begin{equation}
\label{eq:replayloss}
 \mathcal L_e(\boldsymbol\vartheta)
 =
 \frac{1}{N_e}
 \left[
 \sum_{n\in\mathcal V_e}
 \left(\frac{\Delta\hat h_n-\Delta h_n}{\SI{0.3}{mm}}\right)^2
 +
 \sum_{(n,j)\in\mathcal T_e}
 \left(
 \frac{\hat y_{j,n}-y_{j,n}}
 {\SI{0.05}{g.L^{-1}}+0.1|y_{j,n}|}
 \right)^2
 \right].
\end{equation}
Runs receive equal weight and parameter comparisons use identical random seeds. Even segments support fitting and odd segments support validation. Shared receiver and sensor histories make this a within-record validation. A grid search, followed by a multiplicative coordinate search, identifies parameter sets with lower validation loss.

\section*{Data and code availability}
The Task~I and Task~II records (segment histories, cached fields, camera images, parameter snapshots, and replay scripts) and the replay code will be provided upon request, together with the Task~I/II controller and world-model code, the operator checkpoint, the run configurations, and the parameter sets $\boldsymbol\vartheta_0$--$\boldsymbol\vartheta_2$, from which the fits reported here are reproduced exactly.

\section*{Author contributions}
P.G. conceived the study, developed the methods and software, analysed the data, built part of the prototype and wrote the manuscript. G.V. and W.L.R. contributed to the formalisation. E.C. performed the experiments. N.R. and S.M constructed part of the prototype.

\section*{Competing interests}
The authors declare no competing interests.

\FloatBarrier

\bibliographystyle{unsrtnat}
\bibliography{bibliography}

\end{document}